\documentclass[11pt]{article}

\usepackage[T1]{fontenc}
\usepackage{graphicx}
\usepackage{indentfirst}
\usepackage{amsfonts,amsmath,amssymb,amsthm,mathtools}
\allowdisplaybreaks[1]
\usepackage{dsfont,mathrsfs}
\usepackage{tikz,tikz-cd}
\usepackage{fancyhdr,indentfirst}
\usepackage[normalem]{ulem}
\usepackage{multirow,diagbox}
\usepackage[misc]{ifsym}
\usepackage{booktabs,array,tabularx}
\usepackage{enumitem,needspace,microtype}
\usepackage{url}
\usepackage{comment}
\usepackage{xcolor}
\usepackage[round,authoryear]{natbib}
\usepackage[onehalfspacing]{setspace}
\usepackage{footmisc}
\usepackage[colorlinks=true,citecolor=blue,linkcolor=blue,urlcolor=blue]{hyperref}

\setlist[enumerate]{itemsep=2pt,topsep=4pt,leftmargin=*}
\definecolor{DarkGreen}{rgb}{0.2,0.6,0.2}
\definecolor{purple}{rgb}{0.6,0.3,0.8}

\renewcommand{\d}{\mathrm d}
\newcommand{\E}{\mathbb E}
\newcommand{\p}{\mathbb P}
\newcommand{\R}{\mathbb R}

\newcommand{\id}{\mathds{1}}

\renewcommand{\epsilon}{\varepsilon}

\newcommand{\Var}{\mathrm{Var}}

\newcommand{\LSC}{\ensuremath{\mathrm{LSC}}}
\newcommand{\QC}{\ensuremath{\mathrm{QC}}}
\newcommand{\IPC}{\ensuremath{\mathrm{IPC}}}
 \newcommand{\IPM}{\ensuremath{\mathrm{IPM}}}
 \newcommand{\IDC}{\ensuremath{\mathrm{IDC}}}
 \newcommand{\IDM}{\ensuremath{\mathrm{IDM}}}
\newcommand{\CX}{\ensuremath{\mathrm{CX}}}
\newcommand{\CC}{\ensuremath{\mathrm{CC}}}

\newcommand{\SF}{\mathrm{SF}}
\newcommand{\OCE}{\mathrm{OCE}}
\newcommand{\cx}{\mathrm{cx}}

\DeclareMathOperator{\esssup}{ess\,sup}
\DeclareMathOperator{\essinf}{ess\,inf}

\newcommand{\normp}[2]{\lVert #1\rVert_{#2}}

\numberwithin{equation}{section}
\theoremstyle{plain}
\newtheorem{theorem}{Theorem}[section]

\newtheorem{lemma}[theorem]{Lemma}
\newtheorem{proposition}[theorem]{Proposition}
\theoremstyle{definition}
\newtheorem{definition}[theorem]{Definition}
\newtheorem{example}[theorem]{Example}

\theoremstyle{remark}

\title{IID diversification and convexity of risk measures}
\author{
 Qinghua Ren\thanks%
  {University of Toronto and York University,
  Toronto, Ontario, Canada.
  E-mail: \url
  {qinghua.ren@utoronto.ca}.}
\and
Ruodu Wang\thanks{Department of Statistics and Actuarial Science, University of Waterloo, Canada. Email: \url{wang@uwaterloo.ca}.}}
\hypersetup{pdftitle={IID diversification and convexity},pdfauthor={Ruodu Wang}}
\begin{document}
\maketitle
\begin{abstract}
Convexity and quasi-convexity  of risk measures are commonly interpreted as a preference for diversification.
The simplest and most natural 
scenario for diversification is that over a pool of independent and  identically distributed (iid) risks, which widely appears in insurance and economics.  
A natural question is whether a preference for  iid losses already imply convexity or quasi-convexity.  We investigate this question through several notions of diversification for iid 
risks. In particular, we focus on
\emph{iid diversification monotonicity} (IDM), which requires that more balanced allocations of portfolio weights, in the sense of majorization, receive lower risk assessment.
Our main result establishes that IDM is equivalent to functional convexity for shortfall risk measures, optimized certainty equivalents under a mild condition,
and continuous distortion risk measures. Several weaker iid diversification requirements than IDM lead to different implications on functional convexity. These   equivalence relations  do not extend to general law-invariant monetary risk measures outside the considered classes.

\bigskip
\noindent\textbf{Keywords:} 
Law invariance; convex-order consistency; IID diversification; convexity; majorization.
\end{abstract}

\section{Introduction}\label{sec:intro}
Diversification is a fundamental concept in insurance and portfolio management. By spreading exposures across different risks rather than concentrating them in a single position, insurers and investors can reduce the uncertainty of their portfolios. In risk measurement, the benefits of diversification are commonly reflected through subadditivity or convexity, as in coherent and convex risk measures \citep{ArtznerEtAl,FollmerSchied,FrittelliGianin},
or more generally, quasi-convexity \citep{dekel1989asset,CVMM}.  
For monetary risk measures \citep{follmer2016stochastic}, convexity and quasi-convexity are equivalent. 
Since convexity implies diversification in general, 
an immediately question is  
whether some properties of diversification preferences  are sufficiently strong to guarantee convexity.

The answer depends on how diversification is understood. A preference for a diversified portfolio over a single exposure does not necessarily tell us how to compare two portfolios that are both diversified. 
One may consider diversification over all possible assets, as in \cite{FollmerSchied}, 
or diversification over subclasses of risks, as studied by \cite{HLW}.

In this paper, we focus on the most natural form of risks to diversify: 
independent and identically distributed (iid) risks.
This setting is arguably the most natural for risk management, as most investors  and insurers would agree that diversification over iid risks is desirable.  
Despite its natural appearance,  such a setting is not well understood in the literature of risk measures. Indeed, as we will see in this paper, many surprising results arise for several popular classes of risk measures when studying their behaviour for diversification over iid risks. This is the main purpose of the paper. Thus, we aim to answer the following question:
\begin{center}
    What does diversification over iid risks imply for risk measures?
\end{center}

There are several different, yet all natural, formulations of diversification over iid risks, which we will explain below.  
Let $X_1,\ldots,X_n$ be iid losses with common distribution, represented by a  generic random variable
$X$. An portfolio manager  can allocate their exposure among these risks in different proportions, ranging from a fully concentrated position to an equally weighted portfolio. 
For a weight vector $\mathbf w=(w_1,\ldots,w_n)$ with nonnegative weights summing to one, the
resulting portfolio loss is $X^{\mathbf w}=\sum_{i=1}^n w_iX_i$.
The manager evaluates this portfolio using a
law-invariant risk functional $\rho$ under the loss convention.

A natural intuition is that spreading exposure more evenly across independent risks should reduce risk. For example, an equal allocation between two iid risks may be preferable to allocating 75\% of the exposure to one risk and 25\% to the other. More generally, we ask whether every more balanced allocation should receive a lower risk assessment. We formalize this preference through iid diversification monotonicity (IDM), using majorization to compare portfolio weights.
Specifically, writing $\mathbf u\prec\mathbf v$ when $\mathbf u$ is majorized by   $\mathbf v$ \citep{MOA}, intuitively representing that $\mathbf u$ has more even weights than $\mathbf v$, IDM of $\rho$  means  
\[
\mathbf u\prec\mathbf v
\quad\Longrightarrow\quad
\rho(X^{\mathbf u})\le\rho(X^{\mathbf v}).
\]
Thus, IDM captures the intuition that distributing exposure more evenly among iid risks should (weakly) decrease the assessed risk.

We can consider other forms of diversification preference for iid risks. One may simply require that pooling iid risks in equal proportions, or more generally allocating exposure across several iid risks, should be no riskier than retaining a single exposure. Another natural requirement is that increasing the number of risks in an equally weighted pool should not increase the assessed risk. These considerations motivate iid pooling consistency (IPC), iid diversification consistency (IDC), and iid pooling monotonicity (IPM), respectively.

These requirements capture  similar aspects of diversification. While the weaker properties concern diversification relative to a single exposure or comparisons between equally weighted pools, IDM compares arbitrary allocations according to how evenly exposure is distributed. Our central question is whether this stronger preference for diversification among iid risks is sufficient to characterize convexity of a risk functional. We also investigate the relationships among the weaker properties and whether they lead to similar conclusions. Their formal definitions and general implications are presented in Section~\ref{sec:principles}.

Our study is closely related to the literature on diversification preferences and risk attitudes. Convex order provides a natural framework for comparing risks with the same mean through mean-preserving spreads \citep{RothschildStiglitz,Strassen,DenuitEtAl}. Preferences for diversification have been studied under expected utility
\citep{samuelson1967diversification}, beyond expected utility
\citep{dekel1989asset}, and under ambiguity
\citep{chateauneuf2002diversification}.
Behavioral evidence on naive diversification is provided by
\citet{benartzi2001naive}.  More recently, \citet{HLW} investigate diversification preferences for identically distributed risks under different dependence assumptions, including independence and exchangeability.

Another relevant line of research concerns
stochastic comparisons of weighted sums of
random variables. Classical results show that more balanced weights lead to smaller weighted sums of iid risks in convex order
\citep{MarshallProschan1965,MOA}.
Further developments extend these comparisons to more general settings and other stochastic orders; see, for example, \citet{Ma2000} and \citet{Kochar2022}. 
 In contrast, we focus on iid risks, where the dependence structure is fixed, and examine how diversification preferences arising from different portfolio allocations relate to convexity of risk functionals. 
We mainly work with the setting of bounded risks, 
and our results can be easily generalized to integrable risks, which are the standard setting for considering diversification; for non-integrable random variables, stochastic dominance shows different behaviour; see \cite{CEW25b} for diversification penalty for  iid  Pareto risks with infinite-mean.

We first establish the general relationships between
functional convexity and the iid diversification
properties, which yield a natural hierarchy of
diversification preferences. We then investigate
when these implications can be reversed for
different classes of risk functionals.
These implications provide
a natural hierarchy of diversification preferences.
For expected-loss functionals, even the weakest
requirement, iid pooling consistency, characterizes
convexity of both the generating loss function and
the resulting functional. For shortfall risk measures
and optimized certainty equivalents (OCEs), which
are widely used in risk measurement
\citep{FollmerSchied,BenTalTeboulle}, we show that
iid diversification monotonicity is equivalent
to convexity of the generating loss function
and the induced risk functional, under an additional
identification condition for OCEs. 
We obtain a similar characterization for continuous
distortion risk measures, which are closely related
to the dual theory of choice and insurance pricing
\citep{Yaari,WangYoungPanjer,WWW,WWWm}.
In this case, iid diversification monotonicity
is equivalent to concavity of the distortion
function and hence to functional convexity.

We also investigate the limitations of these
characterizations. Through counterexamples, we
show that iid diversification monotonicity does
not generally imply functional convexity for
law-invariant monetary risk measures, and that
weaker iid diversification properties need not
imply diversification monotonicity or one another.
These results clarify the extent to which
diversification preferences characterize convexity
and highlight the importance of the underlying
risk-measure structure.

The remainder of the paper is organized as follows.
Section~\ref{sec:principles} introduces the iid
diversification properties and establishes their
general relationships.
Section~\ref{sec:benchmarks} studies expected-loss
functionals, shortfall risk measures, and OCEs.
Section~\ref{sec:distortionWIM} establishes the
characterization for continuous distortion risk
measures.
Section~\ref{sec:relationships} examines the limitations of iid diversification properties and the
relationships among the weaker requirements.

\section{Diversification of iid losses}\label{sec:principles}
We introduce several diversification requirements for iid losses and establish their general relationships. In particular, we examine how these requirements relate to convex-order consistency and convexity of law-invariant risk functionals.

\subsection{Diversification preferences}\label{subsec:framework}

We work on an atomless probability space $(\Omega,\mathcal F,\p)$, where random variables are identified up to almost-sure equality. 
Let $L^\infty$ denote the space of essentially bounded random variables. 
Throughout
the paper, we consider law-invariant functionals $\rho:L^\infty\to\R$, meaning that $\rho(X)=\rho(Y)$ whenever $X\overset{d}{=}Y$.
The space $L^\infty$ is the standard domain to study for risk measures, and it is sufficient for us to draw the conclusions and insights needed to understand the relationship among iid diversification preferences, which is the main target of this paper.

We adopt the loss convention, under which smaller risk assessments are preferred.
We recall several standard properties of risk
functionals. A functional $\rho: L^\infty\to\R$ is  
\begin{itemize}[leftmargin=*, itemsep=3pt]
\item \emph{normalized} if $\rho(0)=0$;
\item \emph{monotone} if
$X\le Y$ implies $\rho(X)\le\rho(Y)$.
It is \emph{strictly monotone} if
$X\le Y$ and $\p(X<Y)>0$ imply
$\rho(X)<\rho(Y)$;

\item \emph{cash additive} if $\rho(X+c)=\rho(X)+c$ for $X\in L^\infty,\ c\in\R$;

\item \emph{positively homogeneous} if
$\rho(tX)=t\rho(X)$ for all $t\ge0$;

\item \emph{subadditive} if $\rho(X+Y)\le\rho(X)+\rho(Y)$
for all  $X,Y\in L^\infty$;

\item \emph{convex} ($\CX$) if
$\rho(\lambda X+(1-\lambda)Y)
\le \lambda\rho(X)+(1-\lambda)\rho(Y)$
for all $X,Y\in L^\infty$ and $\lambda\in[0,1]$;

\item \emph{quasiconvex} (QC) if
$\rho(\lambda X+(1-\lambda)Y)
\le \max\{\rho(X),\rho(Y)\}$
for all $X,Y\in L^\infty$ and $\lambda\in[0,1]$;

\item \emph{Fatou} if $\rho(X)\le\liminf_{k\to\infty}\rho(X_k)$ whenever
$X_k\to X$ almost surely and $\sup_k\normp{X_k}{\infty}<\infty$; it has the
\emph{Lebesgue property} if, in addition, $\rho(X_k)\to\rho(X)$ for such sequences; 
\item \emph{lower semicontinuous} ($\LSC$) if
$\rho(X)\le \liminf_{n\to\infty}\rho(X_n)$ whenever $\|X_n-X\|_\infty\to 0$,
where $X,X_n\in L^\infty$.
\end{itemize}
A functional $\rho$ is called \emph{monetary} if it is
monotone and cash additive, and \emph{coherent} if
it is additionally positively homogeneous and
subadditive \citep{ArtznerEtAl}. Every coherent risk measure is convex. 
For monetary risk measures, convexity and
quasiconvexity are equivalent. 
Most risk measures considered in this paper are monetary; for relaxations of cash additivity, see \cite{CVMM} and \cite{HWWX26}.
For law-invariant quasiconvex functionals
on $L^\infty$, lower semicontinuity with respect to
the $L^\infty$-norm is equivalent to the Fatou property; see \cite{D12} and \citet{BKMS2021}. 

The properties above are not specific to
independence or identical distribution assumptions.
In particular, convexity, quasiconvexity, and
subadditivity apply to all random variables. Restricting these
comparisons to independent or iid risks leads to
weaker properties, which we formulate next. 
For $n\ge1$, let $\Delta_n$ denote the standard simplex,
\[
 \Delta_n=\left\{\mathbf w\in[0,1]^n:
 \sum_{i=1}^n w_i=1\right\}.
\]
For iid copies $X_1,\ldots,X_n$ of a random loss $X$, write
$\mathbf X=(X_1,\ldots,X_n)$ and, for $\mathbf w\in\Delta_n$, define
\[
 X^{\mathbf w}=\sum_{i=1}^n w_iX_i=\mathbf w\cdot\mathbf X,
 \qquad
 X^{[n]}=\frac1n\sum_{i=1}^nX_i
 =\frac{\mathbf 1\cdot\mathbf X}{n}.
\]
Since $\rho$ is law invariant, its assessment of
$X^{\mathbf w}$ depends only on the distribution of
$X$ and the weights $\mathbf w$.  
For $\mathbf u,\mathbf v\in\Delta_n$, let
$u_{[1]}\ge\cdots\ge u_{[n]}$ and
$v_{[1]}\ge\cdots\ge v_{[n]}$ denote their
coordinates arranged in decreasing order.
We write $\mathbf u\prec\mathbf v$, known as majorization order, if
\[
\sum_{i=1}^k u_{[i]}
\le \sum_{i=1}^k v_{[i]},
\qquad k=1,\ldots,n-1.
\]
Thus, $\mathbf u\prec\mathbf v$ means that
$\mathbf u$ is more balanced than $\mathbf v$.
For example,  $(1/2,1/2)\prec(3/4,1/4)\prec(1,0)$.
Vectors of different lengths can also be compared via $\prec$ 
by adding zero coordinates.

\begin{definition}\label{def:four}
A law-invariant functional $\rho$ satisfies
\emph{iid diversification monotonicity} ($\IDM$) if
\begin{equation}\label{eq:IDM}
\mathbf u\prec\mathbf v
\quad\Longrightarrow\quad
\rho(X^{\mathbf u})\le\rho(X^{\mathbf v}),
\qquad \mathbf u,\mathbf v\in\Delta_n,
\end{equation}
for every $n\ge2$ and every $X\in L^\infty$.
We also consider the following weaker diversification
requirements:
\begin{align*}
\emph{iid diversification consistency}\
(\IDC):\quad&
\rho(X^{\mathbf w})\le\rho(X),
&&\mathbf w\in\Delta_n,\quad n\ge2;\\
\emph{iid pooling monotonicity}\
(\IPM):\quad&
\rho(X^{[n+1]})\le\rho(X^{[n]}),
&&n\ge1;\\
\emph{iid pooling consistency}\
(\IPC):\quad&
\rho(X^{[n]})\le\rho(X),
&&n\ge2.
\end{align*}
All conditions are required to hold for every
$X\in L^\infty$.
\end{definition}

All these properties appear naturally in different financial contexts.  $\IDM$ compares any two portfolios whose weight
vectors are ordered by majorization, and prefers the one with a more balanced weight.
The weaker requirements $\IDC$ and $\IPC$ both
compare diversified portfolios with a single
exposure. While $\IDC$ allows arbitrary portfolio
weights, $\IPC$ considers only equally weighted
portfolios. In contrast, $\IPM$ compares equally
weighted pools of successive sizes.
For a fixed distribution of $X$, $\IDM$ is equivalent
to Schur-convexity of
$\mathbf w\mapsto\rho(X^{\mathbf w})$
on $\Delta_n$, whereas $\IDC$ requires only that
the vertices of $\Delta_n$ be global maximizers.

We use convex order to compare loss distributions.
For integrable random variables $X$ and $Y$, we write
$X\le_\cx Y$ if
\[
\E[\phi(X)]\le\E[\phi(Y)]
\]
for every convex function $\phi$ for which the
expectations exist. This implies $\E[X]=\E[Y]$,
so that $Y$ is a mean-preserving spread of $X$.
A functional $\rho$ is said to be
\emph{convex-order consistent} ($\CC$) if
\begin{equation}\label{eq:CCdefinition}
X\le_\cx Y
\quad\Longrightarrow\quad
\rho(X)\le\rho(Y),
\qquad X,Y\in L^\infty.
\end{equation}
Unlike $\IDM$, convex-order consistency compares arbitrary loss distributions rather than only weighted sums of iid copies. It is different from functional convexity ($\CX$). For law-invariant monetary risk measures, convexity implies convex-order consistency, but the converse does not hold in general \citep{MaoWang2020}. However, the two properties are equivalent for certain classes of risk measures, notably distortion risk measures and their non-monotone versions \citep[Theorem 3]{WWWm}.

\begin{proposition}\label{prop:implications}
For any law-invariant functional $\rho:L^\infty\to\R$, the following
implications hold.
\begin{equation}\label{eq:arrows}
\begin{tikzcd}[column sep=2.8em,row sep=2.8em]
& & \CC \arrow[dr,Rightarrow,"\scriptstyle(iv)"]
& & \IPM \arrow[dr,Rightarrow,"\scriptstyle(vii)"] & \\
\CX \arrow[r,Rightarrow,"\scriptstyle(i)"] &
\QC \arrow[ur,Rightarrow,"\scriptstyle(ii)\,+\LSC"]
\arrow[rr,Rightarrow,"\scriptstyle(iii)"'] & &
\IDM \arrow[ur,Rightarrow,"\scriptstyle(v)"]
\arrow[dr,Rightarrow,"\scriptstyle(vi)"'] 
& & \IPC \\
& & & & 
\IDC \arrow[ur,Rightarrow,"\scriptstyle(viii)"'] &
\end{tikzcd}
\end{equation}
Implication (ii) holds under the additional
assumption that $\rho$ satisfies $\LSC$. 
\end{proposition}

\begin{proof}
\noindent{(i) $\CX\Rightarrow\QC$.}
This follows immediately from the definitions.

\noindent{(ii) $\QC+\LSC\Rightarrow\CC$.}
This follows from Proposition~2.5 and
Theorem~3.6 of \citet{BKMS2021}.

\noindent{(iii) $\QC\Rightarrow\IDM$.}
Suppose that $\mathbf u\prec\mathbf v$. By the majorization theorem,
there exist permutation matrices $P_1,\ldots,P_m$
and coefficients $\lambda_1,\ldots,\lambda_m\ge0$,
with $\sum_{j=1}^m\lambda_j=1$, such that $\mathbf u=\sum_{j=1}^m\lambda_jP_j\mathbf v$.
Let $X_1,\ldots,X_n$ be iid copies of $X$ and define
\[
Y_j=\sum_{i=1}^n(P_j\mathbf v)_iX_i,
\qquad j=1,\ldots,m.
\]
Since the $X_i$ are iid, permuting the weights does
not change the distribution of the weighted sum.
Hence, $Y_j\overset{d}{=}X^{\mathbf v}$ for every $j$.
Moreover, $X^{\mathbf u}
=\sum_{j=1}^m\lambda_jY_j$.
By quasiconvexity and law invariance,
\begin{align*}
\rho(X^{\mathbf u})
=\rho\left(\sum_{j=1}^m\lambda_jY_j\right)
\le\max_{1\le j\le m}\rho(Y_j)
=\rho(X^{\mathbf v}).
\end{align*}
Hence, $\QC$ implies $\IDM$.

\noindent{(iv) $\CC\Rightarrow\IDM$.}
Suppose that $\mathbf u\prec\mathbf v$. Using the representation from (iii), we have
$X^{\mathbf u}=\sum_{j=1}^m\lambda_jY_j$,
where $Y_j\overset{d}{=}X^{\mathbf v}$ for every $j$.
For any convex function $\phi$, Jensen's inequality
therefore yields
\begin{align*}
\E\left[\phi(X^{\mathbf u})\right]
=\E\left[\phi\left(  \sum_{j=1}^m\lambda_jY_j\right)\right]
\le\sum_{j=1}^m\lambda_j\E[\phi(Y_j)]
=\E[\phi(X^{\mathbf v})].
\end{align*}
Thus, $X^{\mathbf u}\le_{\cx}X^{\mathbf v}$, and convex-order
consistency implies
$\rho(X^{\mathbf u})\le\rho(X^{\mathbf v})$.
Therefore, $CC\Rightarrow \IDM$.

\noindent{(v) $\IDM\Rightarrow\IPM$.} 
For every $n\ge1$, it follows that 
\[
\left(\frac1{n+1},\ldots,\frac1{n+1}\right)
\prec
\left(\frac1n,\ldots,\frac1n,0\right).
\]
Hence, $\IDM$ implies
$\rho(X^{[n+1]})\le\rho(X^{[n]})$.

\noindent{(vi) $\IDM\Rightarrow\IDC$.}
For every $\mathbf w\in\Delta_n$, we have $\mathbf w\prec(1,0,\ldots,0)$.
Thus, $\IDM$ gives
$\rho(X^{\mathbf w})\le\rho(X)$.

\noindent{(vii) $\IPM\Rightarrow\IPC$.}
Iterating the pooling inequalities yields
\[
\rho(X^{[n]})
\le\rho(X^{[n-1]})
\le\cdots\le\rho(X^{[1]})
=\rho(X), \ \text{for every}\ n\ge2.
\]

\noindent{(viii) $\IDC\Rightarrow\IPC$.}
Taking $\mathbf w=(1/n,\ldots,1/n)$ in $\IDC$ gives $\rho(X^{[n]})=\rho(X^{\mathbf w})\le\rho(X)$.
\end{proof}

We also note that quasiconvexity, convex-order consistency and
the four iid diversification properties are
preserved under nondecreasing transformations
of the risk functional.
In particular, they are invariant under strictly increasing transformations, since they depend only on the ordering of risk assessments rather than their numerical values.
Functional convexity ($\CX$), by contrast, is not
  preserved under such transformations.

Proposition~\ref{prop:implications} establishes the general implications among convex-order
consistency and the iid diversification requirements.
Most basically, functional convexity implies all four iid requirements for law-invariant
functionals. A natural question is whether the converse holds, namely, whether these requirements
are sufficient to characterize functional convexity.
As we show in the following sections, the answer depends on both the requirement and the class of risk functionals under consideration.
Table~\ref{tab:convexity-status} summarizes
these characterizations.
All results are based on bounded losses and
law-invariant functionals.
``Yes'' means that the corresponding iid
diversification requirement is equivalent to
functional convexity, while ``No'' means that
the corresponding iid
diversification requirement fails to imply functional convexity.

\begin{table}[htbp]
\centering
\caption{Characterization of functional convexity
through iid diversification requirements}
\vspace{4pt}
\label{tab:convexity-status}
\setlength{\tabcolsep}{10pt}
\renewcommand{\arraystretch}{1.25}
\begin{tabular}{@{}lcccc@{}}
\toprule
Functional & $\IDM$ & $\IDC$ & $\IPM$ & $\IPC$\\
\midrule
Expected-loss functional
& Yes & Yes & Yes & Yes\\
Shortfall risk measure
& Yes & No & No & No\\
OCE with separated contact
& Yes & No & No & No\\
Continuous distortion risk measure
& Yes & No & No & No\\
\bottomrule
\end{tabular}
\end{table}

For expected-loss functionals, even the weakest
requirement, \IPC, is sufficient to characterize
functional convexity. For shortfall risk measures,
OCEs satisfying the uniform gap condition, and
continuous distortion risk measures, the
characterization holds through \IDM, but not
through the weaker requirements; this may be surprising given how close these properties are. Specifically,
convexity of the risk functional is equivalent
to convexity of the generating loss function
for the first two classes, and to concavity
of the distortion function for the last class.
Examples~\ref{ex:shortfall_IDC}
and~\ref{ex:OCE_IDC} demonstrate the limitations
of the weaker diversification properties for
shortfall risk measures and OCEs. The necessity
of continuity in the distortion characterization
is illustrated by
Example~\ref{ex:distortion-discontinuous}.
Further relationships among the diversification
properties are investigated in
Section~\ref{sec:relationships}.

\section{Loss-based risk functionals}\label{sec:benchmarks}

We consider risk functionals constructed from
expected values of a generating loss function.
We begin with expected-loss functionals and then
investigate when iid diversification requirements
characterize functional convexity for shortfall
risk measures and OCEs.

\subsection{Expected-loss functionals}
\label{subsec:expected}

Let $\ell:\R\to\R$ be continuous and define
\[
\mathcal E_\ell(X)=\E[\ell(X)],
\qquad X\in L^\infty.
\]
Clearly, the functional $\mathcal E_\ell$ is law invariant, but is not necessarily monetary.
The classic expected-utility model is covered by taking $\ell(x)=-u(-x)$, where $u$ is a utility function on payoffs. Therefore, the following results can also be applied to expected-utility model.

 \begin{proposition}\label{prop:EU}
Let $\ell:\R\to\R$ be continuous. The following
are equivalent for $\mathcal E_\ell$.
\[
\CX\ 
\Longleftrightarrow\ \QC \ \Longleftrightarrow\ 
\CC\ 
\Longleftrightarrow\ 
\IDM\ 
\Longleftrightarrow\ 
\IDC\ 
\Longleftrightarrow\ 
\IPM 
\Longleftrightarrow\ 
\IPC \ \Longleftrightarrow\ \ell\text{ is convex}.
\]
\end{proposition} 
 
\begin{proof}
Clearly, convexity of $\ell$ is equivalent to convexity
of $\mathcal E_\ell$, which in turn implies $\QC$. If $\ell$ is convex,
$X\le_{\cx}Y$ implies $\mathcal E_\ell(X)\leq \mathcal E_\ell(Y)$, so $\mathcal E_\ell$ satisfies $\CC$, and hence
all four iid diversification requirements by
Proposition~\ref{prop:implications}.

It remains to show $\IPC$ implies convexity of $\ell$.
Suppose that $\mathcal E_\ell$ satisfies
$\IPC$. Fix arbitrary $x,y\in\R$ and let $X$
take the values $x$ and $y$, each with
probability $1/2$. For two iid copies $X_1,X_2$,
the average $X^{[2]}=(X_1+X_2)/2$ takes the values
$x$, $(x+y)/2$, and $y$ with probabilities
$1/4$, $1/2$, and $1/4$, respectively.
Applying $\IPC$ gives
\[
\begin{aligned}
\frac14\ell(x)
+\frac12\ell\left(\frac{x+y}{2}\right)
+\frac14\ell(y)
=\mathcal E_\ell(X^{[2]})
\le\mathcal E_\ell(X)
=\frac12\ell(x)+\frac12\ell(y).
\end{aligned}
\]
Rearranging yields
\[
\ell\left(\frac{x+y}{2}\right)
\le\frac{\ell(x)+\ell(y)}2.
\]
Since $x,y\in\R$ are arbitrary,
$\ell$ is midpoint convex.
By continuity, $\ell$ is convex.
\end{proof}

The proposition shows that, for expected-loss
functionals, even the weakest iid diversification
requirement $\IPC$ is sufficient to characterize
functional convexity.


\subsection{Shortfall risk measures}
\label{subsec:shortfall}

Let $\ell:\R\to\R$ be continuous and strictly
increasing, with $\ell(0)=0$. The associated
shortfall risk measure is defined by
\begin{equation}\label{eq:sf}
\rho^{\SF}_{\ell}(X)
=\inf\left\{m\in\R:
\E[\ell(X-m)]\le0\right\},
\qquad X\in L^\infty.
\end{equation}
For any bounded $X$, the function
$m\mapsto\E[\ell(X-m)]$ is continuous and
strictly decreasing, and thus
\begin{equation}\label{eq:sfroot}
\E\left[\ell\left(
X-\rho^{\SF}_{\ell}(X)\right)\right]=0,
\qquad
\rho^{\SF}_{\ell}(X)\ge0
\ \Longleftrightarrow\
\E[\ell(X)]\ge0.
\end{equation}
The functional $\rho^{\SF}_{\ell}$ is normalized,
law invariant, and monetary.
Unlike expected-loss functionals, for which all
four iid diversification requirements characterize functional convexity, shortfall risk measures admit such a characterization only through $\IDM$.

\begin{theorem}
\label{thm:sf}
Let $\ell:\R\to\R$ be continuous and strictly increasing,
with $\ell(0)=0$. Then
\[
\CX
\ \Longleftrightarrow\ \QC\ \Longleftrightarrow\ 
\CC
\ \Longleftrightarrow\ 
\IDM \ \Longleftrightarrow\ \ell\text{ is convex}.
\]
\end{theorem}

\begin{proof}
If $\ell$ is convex, the acceptance set $\mathcal A=\{Z:\E\left[\ell(Z)\right]\le0\}$ is convex. Since $\rho^{\SF}_\ell(X)=\inf\{m:X-m\in\mathcal A\}$, this implies convexity of $\rho^{\SF}_\ell$, which in turn implies $\QC$. For $X\le_\cx Y$, letting $m=\rho^{\SF}_\ell(Y)$ gives $\E\left[\ell(X-m)\right]\le\E\left[\ell(Y-m)\right]=0$,
so $\rho^{\SF}_\ell(X)\le\rho^{\SF}_\ell(Y)$. Thus $\CC$ holds.
Since both $\QC$ and $\CC$ imply $\IDM$ by
Proposition~\ref{prop:implications}, it remains to show that $\IDM$ implies convexity of $\ell$.

Conversely, assume $\IDM$. We show that $\ell$ is midpoint convex. Fix $x\in\R$ and $t>0$. It suffices to show that $\ell(x-t)+\ell(x+t)\ge 2\ell(x)$.
Choose $d>\max\{|x|,t\}$, and let $Y$ take values
$x-d$ and $x+d$ with probabilities $p$ and $1-p$,
respectively. Let $Y_1,Y_2$ be iid copies of $Y$,
and set
\[
\mathbf u=(1/2,1/2),\qquad
\mathbf v=((1-t/d)/2,(1+t/d)/2).
\]
Since $d>t$, we have $\mathbf u\prec\mathbf v$.
Also, we have
\begin{align*}
\E[\ell(Y^{\mathbf u})]
&=p^2\ell(x-d)+2p(1-p)\ell(x)
 +(1-p)^2\ell(x+d),\\
\E[\ell(Y^{\mathbf v})]
&=p^2\ell(x-d)
 +p(1-p)\ell(x-t)
+p(1-p)\ell(x+t)
 +(1-p)^2\ell(x+d).
\end{align*}
Since $x-d<0<x+d$ and $\ell$ is strictly
increasing with $\ell(0)=0$, we have
$\ell(x-d)<0<\ell(x+d)$.
As $\E[\ell(Y^{\mathbf u})]$ is continuous
in $p$ and takes the values $\ell(x+d)>0$
at $p=0$ and $\ell(x-d)<0$ at $p=1$,
there exists $p\in(0,1)$ such that $\E[\ell(Y^{\mathbf u})]=0$.
By \eqref{eq:sfroot},
$\rho_\ell^{\SF}(Y^{\mathbf u})=0$.
Hence, $\IDM$ implies $\rho_\ell^{\SF}(Y^{\mathbf v})
\ge \rho_\ell^{\SF}(Y^{\mathbf u})=0$.
Applying \eqref{eq:sfroot} again yields
$\E[\ell(Y^{\mathbf v})]\ge0$. Therefore,
\[
0\le \E[\ell(Y^{\mathbf v})]
     -\E[\ell(Y^{\mathbf u})]
=p(1-p)\bigl[
\ell(x-t)+\ell(x+t)-2\ell(x)
\bigr].
\]
Since $p(1-p)>0$, we obtain $\ell(x-t)+\ell(x+t)\ge 2\ell(x)$.
As $x$ and $t$ are arbitrary, $\ell$ is midpoint
convex, and hence convex by continuity.
\end{proof}

We next examine the implications of $\IDC$ and $\IPM$
for shortfall risk measures. While these properties do not generally imply convexity of the loss function, they impose a weaker restriction on its shape.
In particular, either property requires the loss
function to satisfy midpoint convexity across zero, as shown in the following proposition.

\begin{proposition}
Let $\ell:\mathbb R\to\mathbb R$ be continuous
and strictly increasing, with $\ell(0)=0$.
If the associated shortfall risk measure
$\rho_\ell^{\mathrm{SF}}$ satisfies either
\IDC\ or \IPM, then
\begin{equation}\label{eq:crosszero}
2\ell\left(\frac{x+y}{2}\right)
\le \ell(x)+\ell(y),
\qquad x<0<y.
\end{equation}
\end{proposition}

\begin{proof}
Fix $x<0<y$ and let $X$ take values
$x$ and $y$ with probabilities $p={\ell(y)}/{(\ell(y)-\ell(x))}$ and $1-p$,
respectively. Then
$\E[\ell(X)]=0$, so
$\rho_\ell^{\mathrm{SF}}(X)=0$.
Let $X_1,X_2$ be IID copies of $X$.
Either \IDC or \IPM implies
\[
\rho_\ell^{\mathrm{SF}}
\left(\frac{X_1+X_2}{2}\right)
\le \rho_\ell^{\mathrm{SF}}(X)=0.
\]
Consequently,
\[
\begin{aligned}
0
\ge \E\left[
\ell\left(\frac{X_1+X_2}{2}\right)
\right]
=p(1-p)\left[
2\ell\left(\frac{x+y}{2}\right)
-\ell(x)-\ell(y)
\right],
\end{aligned}
\]
where we apply $\E[\ell(X)]=0$.
Since $p(1-p)>0$, the result follows.
\end{proof}

Although $\IDM$ characterizes functional convexity,
the weaker requirements $\IDC$, $\IPM$, and $\IPC$
do not, even when imposed jointly.
The preceding proposition shows that either
\IDC\  or \ \IPM\  imposes midpoint convexity
of the loss function across zero. However,
this necessary condition does not extend to
global convexity, even when both properties
are satisfied. The following example
illustrates this distinction.

\begin{example}\label{ex:shortfall_IDC}
Let
\[
\ell(x)=e^x-e^{x/2}+\frac{x}{2},
\qquad x\in\mathbb R,
\]
and consider the associated shortfall risk measure
$\rho_\ell^{\mathrm{SF}}(X)$.
Then we can show that $\rho_\ell^{\mathrm{SF}}$ satisfies \IDC\  and \IPM, but
is not convex.

\begin{proof}
We first establish \IDC. Fix a bounded random
variable $X$, let $X_1,\ldots,X_n$ be IID
copies of $X$, and take
$\mathbf w=(w_1,\ldots,w_n)\in\Delta_n$.
Write $m=\rho_\ell^{\mathrm{SF}}(X)$.
Since $\ell$ is continuous and strictly
increasing, the shortfall equation has
a unique solution, and hence $\mathbb E[\ell(X-m)]=0$.
In order to show $\rho_\ell^{\mathrm{SF}}(X^{\mathbf w})\leq m$, 
it suffices to prove
$\mathbb E[\ell(X^{\mathbf w}-m)]\le0$ since $\mathbb E[\ell(X^{\mathbf w}-\rho_\ell^{\mathrm{SF}}(X^{\mathbf w}))]=0$.

For $t\ge0$, let
\[
M(t)=\E[e^{t(X-m)}],
\qquad
R(t)=\frac{M(t)}{\prod_{i=1}^n M(w_it)}.
\]
Since $\log M$ is convex, we have
\[
\frac{d}{dt}\log R(t)
=\sum_{i=1}^n w_i
\left[
(\log M)'(t)-(\log M)'(w_it)
\right]\ge0.
\]
Thus, $R(t)$ is increasing and hence
$1\le R(1/2)\le R(1)$.
Moreover, $\ell(x)\le e^x-1$ implies $M(1)\ge1$,
while Cauchy-Schwarz gives $M(1/2)\le\sqrt{M(1)}\le M(1)$.
Consequently,
\begin{align}\label{ineq:M_1}
\E[e^{X-m}-e^{X^{\mathbf w}-m}]
=M(1)-\frac{M(1)}{R(1)}
\ge M(1/2)-\frac{M(1/2)}{R(1/2)}
=\E[e^{(X-m)/2}
-e^{(X^{\mathbf w}-m)/2}].
\end{align}
Since $\E[X^{\mathbf w}]=\E[X]$,
it follows that $\E[\ell(X^{\mathbf w}-m)]
\le\E[\ell(X-m)]=0$.
Hence, $\rho_\ell^{\mathrm{SF}}(X^{\mathbf w})
\le\rho_\ell^{\mathrm{SF}}(X)$ and thus $\rho_\ell^{\mathrm{SF}}$ satisfies \IDC.

We next verify \IPM. Fix $n\ge1$ and let
$p=\rho_\ell^{\mathrm{SF}}(X^{[n]})$.
For $t\ge0$, define
\[
M_n(t)=\E[e^{t(X^{[n]}-p)}],
\qquad
R_n(t)=\frac{M_n(t)}{M_{n+1}(t)}.
\]
Writing $K(t)=\log\E[e^{tX}]$,
independence yields $M_n(t)=\exp\bigl(nK(t/n)-tp\bigr)$.
Since $K$ is convex,
\[
\frac{d}{dt}\log R_n(t)
=K'(t/n)-K'(t/(n+1))\ge0.
\]
Hence, $1\le R_n(1/2)\le R_n(1)$.
Since $M_n(1)\ge1$ and 
$M_n(1/2)\le\sqrt{M_n(1)}\le M_n(1)$,
we have
\begin{align*}
M_n(1)-M_{n+1}(1)
=M_n(1)\left(1-\frac1{R_n(1)}\right)
\ge M_n(1/2)
\left(1-\frac1{R_n(1/2)}\right)
=M_n(1/2)-M_{n+1}(1/2).
\end{align*}
Since $\E[X^{[n]}]=\E[X^{[n+1]}]$,
$\E[\ell(X^{[n+1]}-p)]
\le\E[\ell(X^{[n]}-p)]=0$.
Therefore, $\rho_\ell^{\mathrm{SF}}(X^{[n+1]})
\le\rho_\ell^{\mathrm{SF}}(X^{[n]})$,
implying \IPM.

Finally, we show that $\ell$ is midpoint
convex across zero, but not globally convex.
For any $x<0<y$,
\[
\begin{aligned}
\ell(x)+\ell(y)
-2\ell\left(\frac{x+y}{2}\right)
=(e^{x/4}-e^{y/4})^2
\left[(e^{x/4}+e^{y/4})^2-1\right]
\ge0,
\end{aligned}
\]
where the inequality follows from $e^{y/4}>1$.
Thus, $\ell$ is midpoint convex across zero.
However,
\[
\ell''(x)=e^x-\frac14e^{x/2}<0,
\qquad x<-\log16,
\]
so $\ell$ is not globally convex.
\end{proof}
\end{example}

\subsection{Optimized certainty equivalents}\label{subsec:OCE}

Let $\ell:\R\to\R$ be continuous and nondecreasing,
satisfying $\ell(0)=0$, $\ell(x)\ge x$, $x\in\R$.
The associated optimized certainty equivalent (OCE)
is defined by
\begin{equation}\label{eq:oce-limit}
\rho^{\OCE}_{\ell}(X)
=\inf_{m\in\R}
\left\{m+\E[\ell(X-m)]\right\},
\qquad X\in L^\infty.
\end{equation}
The functional $\rho^{\OCE}_{\ell}$ is normalized,
law invariant and monetary. Moreover,
\[
\E[X]\le\rho^{\OCE}_{\ell}(X)
\le\E[\ell(X)]<\infty,
\]
so it is finite on $L^\infty$.
To characterize its convexity, define
$g(x)=\ell(x)-x$. Since $g\ge0$ and $g(0)=0$,
we can rewrite \eqref{eq:oce-limit} as
\begin{equation}\label{eq:excess}
\rho^{\OCE}_{\ell}(X)
=\E[X]+\inf_{m\in\R}\E[g(X-m)].
\end{equation}

We impose the following condition on the
generating loss function, referred to as the
\emph{uniform gap condition}:
\begin{equation}\label{eq:sep}
\inf_{|x|\ge\delta}g(x)>0,
\qquad \text{for every }\delta>0.
\end{equation}
This condition ensures that $g$ vanishes only
at zero and remains uniformly bounded away
from zero outside any neighborhood of zero.
It holds, for example, if $g(x)>0$ for all
$x\ne0$ and $g(x)\to\infty$ as $|x|\to\infty$.
The uniform gap condition will be used to
establish the characterization of convexity
for OCEs in the following theorem.

\begin{theorem}
\label{thm:oce}
Let $\ell:\R\to\R$ be continuous and nondecreasing,
satisfying $\ell(0)=0$, $\ell(x)\ge x$, $x\in\R$
and the uniform gap
condition
\eqref{eq:sep}.
Then, on $L^\infty$, it holds that
\[
\CX \ \Longleftrightarrow\ \QC
\ \Longleftrightarrow\ 
\CC
\ \Longleftrightarrow\ 
\IDM \ \Longleftrightarrow\  \ell\text{ is convex}.
\]
\end{theorem}

\begin{proof}
If $\ell$ is convex, then $\rho^{\OCE}_\ell$ is convex by \eqref{eq:oce-limit}, which implies $\QC$. Moreover, for $X\le_\cx Y$ and every $m\in\R$,
\[
m+\E\ell(X-m)\le m+\E\ell(Y-m),
\]
and taking infima gives $\CC$, hence $\IDM$.

Conversely, assume $\IDM$. Fix $z\in\R$ and
$\lambda\in[0,1]$. Let $Y_1,Y_2$ be iid
random variables taking values $z$ and $0$
with probabilities $p$ and $1-p$, respectively.
Set $\mathbf u=(1/2,1/2)$ and $\mathbf v=(\lambda,1-\lambda)$.
Since $\mathbf u\prec\mathbf v$, $\IDM$ gives
$\rho^{\OCE}_\ell(Y^{\mathbf u})
\le \rho^{\OCE}_\ell(Y^{\mathbf v})$.
We first establish that, for any
$\mathbf w=(w_1,w_2)\in\Delta_2$, it follows that 
\begin{equation}\label{eq:oce}
\lim_{p\downarrow0}
\frac{\rho^{\OCE}_\ell(Y^{\mathbf w})}{p}
=\ell(w_1z)+\ell(w_2z).
\end{equation}
Recall that $g(x)=\ell(x)-x\ge0$ and $g(0)=0$.
By \eqref{eq:excess},
\[
\rho^{\OCE}_\ell(Y^{\mathbf w})
=pz+\inf_{m\in\R}F_p(m),
\]
where $F_p(m)=(1-p)^2g(-m)+p(1-p)\bigl[g(w_1z-m)+g(w_2z-m)\bigr]+p^2g(z-m)$.
Taking $m=0$ gives
\begin{align}\label{ineq:F_p}
    0\le\inf_{m\in\R}F_p(m)
\le F_p(0)
=p\bigl[g(w_1z)+g(w_2z)\bigr]+O(p^2).
\end{align}
Hence,
\begin{align}\label{ineq:low_bound}
  \limsup_{p\downarrow0}
\frac{\inf_{m\in\R}F_p(m)}{p}
\le g(w_1z)+g(w_2z).  
\end{align}
For each $p>0$, choose $m_p\in\R$ such that
$F_p(m_p)\le\inf_{m\in\R}F_p(m)+p^2$.
Since $g\ge0$, we have
\[
0 \leq (1-p)^2g(-m_p)
\le F_p(m_p)=O(p),
\]
where the last estimate follows from
\eqref{ineq:F_p}. Dividing by $(1-p)^2$
and letting $p\downarrow0$ yields
$g(-m_p)\to0$.
By the uniform gap condition, this implies
$m_p\to0$. Thus, by continuity of $g$,
\[
\begin{aligned}
\liminf_{p\downarrow0}
\frac{F_p(m_p)}p
\ge\lim_{p\downarrow0}(1-p)
\bigl[
g(w_1z-m_p)+g(w_2z-m_p)
\bigr]
=g(w_1z)+g(w_2z).
\end{aligned}
\]
Combining this with \eqref{ineq:low_bound}
yields
\[
\lim_{p\downarrow0}
\frac{\inf_{m\in\R}F_p(m)}p
=g(w_1z)+g(w_2z).
\]
Therefore,
\[
\begin{aligned}
\lim_{p\downarrow0}
\frac{\rho^{\OCE}_\ell(Y^{\mathbf w})}{p}
=z+g(w_1z)+g(w_2z)
=\ell(w_1z)+\ell(w_2z),
\end{aligned}
\]
establishing \eqref{eq:oce}.
Applying \eqref{eq:oce}
to $\mathbf u$ and $\mathbf v$ gives
\begin{equation}\label{eq:oce-midpoint}
2\ell(z/2)
\le\ell(\lambda z)+\ell((1-\lambda)z).
\end{equation}
For any $x,y$ with $xy>0$, taking
$z=x+y$ and $\lambda=x/(x+y)$ yields $2\ell\left({(x+y)}/{2}\right)
\le\ell(x)+\ell(y)$.
Thus, $\ell$ is midpoint convex, and hence
convex by continuity, on each half-line.
Moreover, since $\ell(0)=0$ and $\ell(x)\ge x$,
for any $x<0<y$,
\[
\frac{\ell(0)-\ell(x)}{-x}
\le 1 \le
\frac{\ell(y)-\ell(0)}{y}.
\]
These inequalities, together with convexity
on each half-line, imply that $\ell$ is convex
on $\R$.
\end{proof}

The following example illustrates the role of the uniform
gap condition in Theorem~\ref{thm:oce}.
Without this condition, a nonconvex loss function may generate a convex OCE, so the equivalence between
convexity of an OCE and convexity of its generating loss
function may not hold.

\begin{example}
\label{rem:identification}
Consider
\begin{equation}\label{eq:degenerate}
\ell_0(x)=
\begin{cases}
e^x-1, & x\le0,\\
x+\frac12x^2e^{-x}, & x>0.
\end{cases}
\end{equation}
The function $\ell_0$ is $C^2$, strictly
increasing, and satisfies
$\ell_0(0)=0$ and $\ell_0(x)\ge x$.
However, it is not convex, since
$\ell_0''(2)=-e^{-2}<0$.
The corresponding OCE satisfies
\begin{equation}\label{eq:oce-mean}
\rho^{\OCE}_{\ell_0}(X)=\E[X],
\qquad X\in L^\infty,
\end{equation}
and is therefore convex.
Indeed, setting $g(x)=\ell_0(x)-x$,
we have $g\ge0$ and $g(x)\to0$
as $x\to+\infty$. Hence, for bounded $X$,
\[
0\le\inf_{m\in\R}\E[g(X-m)]
\le\lim_{m\to-\infty}\E[g(X-m)]=0.
\]
The representation \eqref{eq:excess}
then yields \eqref{eq:oce-mean}.
Thus, without separated contact, a nonconvex
generator may induce a convex OCE, showing
why an identification assumption is needed
for the converse characterization.
\end{example}

\begin{example}\label{ex:OCE_IDC}
We revisit the loss function $\ell$ introduced
in Example~\ref{ex:shortfall_IDC}, where it is
shown that the associated shortfall risk measure
satisfies \IDC\ and \IPM\ without being convex.
We show that the corresponding OCE
$\rho_\ell^{\mathrm{OCE}}$ also satisfies
\IDC\  and \IPM, but is not convex.
\end{example}

\begin{proof}
We first verify that $\ell$ satisfies the
assumptions for OCEs.
Writing $y=e^{x/2}>0$, we have $\ell(x)-x=y^2-y-\log y\ge0$
with equality only at $y=1$, since
\[
\frac{d}{dy}(y^2-y-\log y)
=\frac{(2y+1)(y-1)}{y}.
\]
Moreover, $\ell(x)-x\to\infty$ as
$|x|\to\infty$. Thus, $\ell$ satisfies
the normalization and uniform gap
conditions.

We next show \IDC. Fix $X\in L^\infty$
and $\mathbf w\in\Delta_n$, and let $m$
be a minimizer in the OCE representation
of $X$. For $t\ge0$, define $M(t)=\E[e^{t(X-m)}]$ and $R(t)={M(t)}/
{\prod_{i=1}^n M(w_it)}$.
The first-order condition gives
\[
1=\E[\ell'(X-m)]
=M(1)-\frac12M(1/2)+\frac12,
\]
and hence $M(1)={(M(1/2)+1)}/{2}$.
Since $M(1/2)^2\le M(1)$ by
Cauchy-Schwarz inequality, we obtain
$M(1/2)\le1$, which implies $M(1/2)\le M(1)$.

By \eqref{ineq:M_1} and $\E[X^{\mathbf w}]=\E[X]$,
we have $\E[\ell(X^{\mathbf w}-m)]
\le\E[\ell(X-m)]$.
Therefore,
\[
\begin{aligned}
\rho_\ell^{\mathrm{OCE}}(X^{\mathbf w})
\le m+\E[\ell(X^{\mathbf w}-m)]
\le m+\E[\ell(X-m)]
=\rho_\ell^{\mathrm{OCE}}(X),
\end{aligned}
\]
implying \IDC.

To verify \IPM, fix $n\ge1$ and let
$m$ minimize the OCE objective of
$X^{[n]}$. Define $M_n(t)=\E[e^{t(X^{[n]}-m)}]$ and $R_n(t)={M_n(t)}/{M_{n+1}(t)}$.
Writing $K(t)=\log\E[e^{tX}]$,
independence gives
\[
\frac{d}{dt}\log R_n(t)
=K'(t/n)-K'(t/(n+1))\ge0,
\]
by convexity of $K$.
Thus $R_n$ is nondecreasing, with
$R_n(0)=1$. The same first-order
condition and Cauchy--Schwarz argument
give $M_n(1/2)\le M_n(1)$.
Repeating the preceding comparison yields
$\E[\ell(X^{[n+1]}-m)]
\le\E[\ell(X^{[n]}-m)]$
and consequently $\rho_\ell^{\mathrm{OCE}}(X^{[n+1]})
\le\rho_\ell^{\mathrm{OCE}}(X^{[n]})$.
Hence, $\rho_\ell^{\mathrm{OCE}}$
also satisfies \IPM.

Finally, since $\ell$ is not convex,
the characterization theorem for OCEs
implies that $\rho_\ell^{\mathrm{OCE}}$
is not convex.
\end{proof}

\section{Distortion risk measures}
\label{sec:distortionWIM}

In this section, we investigate whether iid
diversification monotonicity characterizes
functional convexity for distortion risk measures.
A \emph{distortion function} is a nondecreasing
function $h:[0,1]\to[0,1]$ satisfying
$h(0)=0$ and $h(1)=1$, not necessarily
continuous. The associated distortion risk
measure is defined by
\begin{equation}\label{eq:distortion}
\rho_h(X)
=\int_0^\infty h(\p(X>x))\,\d x
+\int_{-\infty}^0
\bigl[h(\p(X>x))-1\bigr]\,\d x,
\qquad X\in L^\infty.
\end{equation}
The functional $\rho_h$ is normalized,
monetary, positively homogeneous, and
law invariant.
It is well known that concavity of the
distortion function implies convexity
of the associated risk measure
\citep{WWWm,WWW}.
Consequently, a concave distortion
function also guarantees \IDM.
Our main question is whether this implication
can be reversed: does \IDM\ necessarily
imply concavity of the distortion function.

We establish this converse for continuous
distortion functions, without imposing
differentiability. The key step is to
derive concavity of $h$ from comparisons
of weighted sums of iid losses.
To this end, we first introduce a
localization lemma that identifies the
effect of small independent perturbations
on a distortion risk measure.
Its proof is
provided in Appendix~\ref{app:localization}.

Let $B\in L^\infty$ have the mixture distribution
\begin{equation}\label{eq:Bmixture}
B \sim
r\delta_0+\sum_{i=1}^k
r_i\,\mathrm{Unif}[a_i,b_i],
\end{equation}
where $\delta_0$ is the Dirac measure at zero
and $\mathrm{Unif}[a_i,b_i]$ denotes the uniform
distribution on $[a_i,b_i]$.
Assume $r,r_i>0$, $r+\sum_{i=1}^k r_i=1$,
and that the intervals satisfy $a_i<b_i$, are pairwise disjoint, and $0\notin[a_i,b_i]$
for all $i$.
Set $q=\p(B>0)$.

\begin{lemma}\label{lem:localization}
Let $h$ be a continuous distortion function and
let $B$ have the mixture distribution in
\eqref{eq:Bmixture}.
For any $V,W\in L^\infty$, each independent
of $B$, with $\E V=\E W$, we have
\begin{align}
\label{eq:localizationlimit}
&\lim_{\varepsilon\downarrow0}
\frac{1}{\varepsilon}
\Bigl[
\rho_h((1-2\varepsilon)B+\varepsilon V)
-\rho_h((1-2\varepsilon)B+\varepsilon W)
\Bigr]\nonumber\\
&=
\int_\R
\left[
h\bigl(q+r\p(V>z)\bigr)
-h\bigl(q+r\p(W>z)\bigr)
\right]\d z.
\end{align}
\end{lemma}

\begin{proof}
See Appendix~\ref{app:localization}.
\end{proof}

\begin{theorem}
\label{thm:WIMdistortion}
Let $h$ be a continuous distortion function.
Then, on $L^\infty$, the following are equivalent:
\[
\CX \ \Longleftrightarrow\ \QC
\ \Longleftrightarrow\ 
\CC
\ \Longleftrightarrow\ 
\IDM \ \Longleftrightarrow\  h\text{ is concave}.
\]
\end{theorem}

\begin{proof}
If $h$ is concave, then $\rho_h$ is convex, which implies $\QC$.
Moreover, $\rho_h$ is consistent with convex order.
Since both $\QC$ and $\CC$ imply $\IDM$ by
Proposition~\ref{prop:implications}, it remains to show that $\IDM$ implies concavity of $h$.

Conversely, assume $\IDM$. We show that
$h$ is concave. Fix $0<q<q+r<1$ and
$0<p<q$. For $\eta\in(0,1/3)$, let
$Y_\eta$ have the distribution
\begin{equation}\label{eq:localmixture}
\begin{array}{c|cccc}
&\mathrm{Unif}[-\eta,-\eta/2]
&\delta_0
&\mathrm{Unif}[\eta/2,\eta]
&\mathrm{Unif}[1,1+\eta]\\ \hline
\text{Probability}
&1-q-r&r&q-p&p.
\end{array}
\end{equation}
In particular,
$\p(Y_\eta>0)=q$ and $\p(Y_\eta=0)=r$.
Let $Y_{\eta,0},Y_{\eta,1},Y_{\eta,2}$
be iid copies of $Y_\eta$.
For $0<\varepsilon<1/4$, set
$\mathbf u=(1-2\varepsilon,\varepsilon,\varepsilon)$
and $\mathbf v=(1-2\varepsilon,2\varepsilon,0)$.
Since $\mathbf u\prec\mathbf v$,
$\IDM$ gives
\[
\begin{aligned}
\rho_h\bigl(
(1-2\varepsilon)Y_{\eta,0}
+\varepsilon Y_{\eta,1}
+\varepsilon Y_{\eta,2}\bigr)
\le
\rho_h\bigl(
(1-2\varepsilon)Y_{\eta,0}
+2\varepsilon Y_{\eta,1}\bigr).
\end{aligned}
\]
Write $V_\eta=Y_{\eta,1}+Y_{\eta,2}$ and $W_\eta=2Y_{\eta,1}$.
Since $\E[V_\eta]=\E[W_\eta]$,
Lemma~\ref{lem:localization}, applied as
$\varepsilon\downarrow0$, yields
\begin{equation}\label{eq:localintegral}
\int_\R
\left[
h\bigl(q+r\p(V_\eta>z)\bigr)
-h\bigl(q+r\p(W_\eta>z)\bigr)
\right]\d z
\le0.
\end{equation}

We next let $\eta\downarrow0$.
Let $B_{p,1},B_{p,2}$ be independent
Bernoulli random variables with parameter $p$.
By coupling each $Y_{\eta,i}$ with
$B_{p,i}$ according to the last component
of \eqref{eq:localmixture}, we have
\[
|Y_{\eta,i}-B_{p,i}|\le\eta
\quad\text{a.s.},\qquad i=1,2.
\]
Consequently,
\[
\begin{aligned}
|V_\eta-(B_{p,1}+B_{p,2})|
\le2\eta,\ 
|W_\eta-2B_{p,1}|
\le2\eta.
\end{aligned}
\]
By continuity of $h$ and dominated
convergence, \eqref{eq:localintegral}
passes to the Bernoulli limit.
For $0\le z<2$, the survival probabilities
of the limiting random variables are
\[
\p(B_{p,1}+B_{p,2}>z)
=
\begin{cases}
2p-p^2,&0\le z<1,\\
p^2,&1\le z<2,
\end{cases}
\]
and $\p(2B_{p,1}>z)=p$, $0\le z<2$.
Outside $[0,2)$, the survival probabilities coincide. 
Thus, \eqref{eq:localintegral} yields
\[
2h(q+rp)\ge
h(q+rp^2)+h\bigl(q+r(2p-p^2)\bigr).
\]

Fix $x\in(0,1)$ and choose $p\in(0,x)$.
For
\[
0<d<\min\{(x-p)(1-p),\,p(1-x)\},
\]
set $q=x-{d}/{(1-p)}$ and $r={d}/{(p(1-p))}$.
Then $0<p<q<q+r<1$, and
\[
q+rp=x,\qquad
q+rp^2=x-d,\qquad
q+r(2p-p^2)=x+d.
\]
Consequently, $2h(x)\ge h(x-d)+h(x+d)$
for such $d$.
Since $x\in(0,1)$ is arbitrary, the above
inequality implies local midpoint concavity
of $h$. By continuity, $h$ is locally concave.
Since a locally concave function on an interval
is concave \citep[Theorem~6.2.16]{Papadopoulos2005}, and hence on
$[0,1]$ by continuity.
\end{proof}

\begin{example}[Failure without continuity]
\label{ex:distortion-discontinuous}
The continuity assumption in
Theorem~\ref{thm:WIMdistortion} cannot be omitted.
Consider the distortion function $h(p)=\id_{\{p=1\}}$, $p\in[0,1]$.
The function $h$ is convex but not concave,
and its associated distortion risk measure is $\rho_h(X)=\operatorname{ess\,inf}X$.
Since the essential infimum is additive
for independent random variables, for any
iid $X_1,\ldots,X_n$ and $\mathbf w\in\Delta_n$,
\[
\operatorname{ess\,inf}
\left(\sum_{i=1}^n w_iX_i\right)
=\sum_{i=1}^n w_i\operatorname{ess\,inf}X_i
=\operatorname{ess\,inf}X.
\]
Hence, $\rho_h$ satisfies $\IDM$ with equality.
However, $\rho_h$ is not convex.
This shows that $\IDM$ does not characterize
functional convexity when continuity of
the distortion is dropped.
\end{example}

\section{Relationships among diversification properties}
\label{sec:relationships}

Proposition~\ref{prop:implications} establishes
the general implications among convex-order
consistency and the iid diversification properties.
The characterization results in
Sections~\ref{sec:benchmarks}
and~\ref{sec:distortionWIM} further show that
\CX, \CC, and \IDM\ are equivalent for shortfall
risk measures, OCEs satisfying the uniform gap
condition, and continuous distortion risk measures.
We now examine the limitations of these
relationships, focusing on whether the weaker
diversification properties imply \IDM\ and
whether they are comparable with one another.
Table~\ref{tab:diversification_examples}
summarizes the corresponding counterexamples.

\begin{table}[htbp]
\centering
\caption{Counterexamples separating iid diversification
properties. ``Yes'' indicates that a property holds for that specific example,
while ``No'' indicates that it fails.}
\label{tab:diversification_examples}
\vspace{0.1cm}
\setlength{\tabcolsep}{4pt}
\renewcommand{\arraystretch}{1.3}
\begin{tabularx}{\linewidth}{
@{}
>{\raggedright\arraybackslash}X
>{\centering\arraybackslash}p{0.21\linewidth}
*{6}{c}
@{}
}
\toprule
Example & Failed implication
& \CX & \CC & \IDM & \IDC & \IPM & \IPC\\
\midrule

Shortfall and OCE
(Exs.~\ref{ex:shortfall_IDC}
and~\ref{ex:OCE_IDC})
& $\IDC/\IPM\nRightarrow\IDM$
& No & No & No & Yes & Yes & Yes\\

Distribution-based functional
(Ex.~\ref{ex:D2})
& $\IDC\nRightarrow\IPM$
& No & No & No & Yes & No & Yes\\

Moment-based functional
(Ex.~\ref{ex:IPMnotIDC})
& $\IPM\nRightarrow\IDC$
& No & No & No & No & Yes & Yes\\

\bottomrule
\end{tabularx}
\end{table}

We first consider whether the condition of 
of \IDC\ or \IPM\ is sufficient to imply \IDM.
Examples~\ref{ex:shortfall_IDC}
and~\ref{ex:OCE_IDC} show that this is not
the case, even for shortfall risk measures and
OCEs. Both examples are constructed using
the same nonconvex loss function.
The resulting risk measures satisfy both
\IDC\ and \IPM, but fail \IDM.
Thus, even the joint requirement of diversification
relative to a single exposure and monotonicity
in the size of equally weighted pools does not
guarantee a preference for every more balanced
allocation.

We next examine whether \IDC\ and \IPM\ imply
one another. Although both properties imply
\IPC, they impose different restrictions on
portfolio comparisons. The following two
examples show that neither implication holds
for general law-invariant functionals.

\begin{example}[$\IDC\nRightarrow\IPM$]
\label{ex:D2}
Let $\mathcal D_2$ denote the class of
distributions of sums of two iid bounded
random variables. For $X\in L^\infty$, define
\[
\rho(X)=\E X+
(\esssup X-\essinf X)
\id_{\{\mathcal L(X)\notin\mathcal D_2\}}.
\]
Then $\rho$ is normalized, law invariant.
Since $\mathcal D_2$ is invariant under
translations and positive scaling, $\rho$
is cash additive and positively homogeneous.
Let $X_1,\ldots,X_n$ be iid copies of $X$
and $\mathbf w\in\Delta_n$.
By independence, we have $\E X^{\mathbf w}=\E X$, $\esssup X^{\mathbf w}=\esssup X$ and $\essinf X^{\mathbf w}=\essinf X$.
If $\mathcal L(X)\notin\mathcal D_2$,
then
\[
\rho(X^{\mathbf w})
\le \E X+\esssup X-\essinf X
=\rho(X).
\]
If $\mathcal L(X)\in\mathcal D_2$, write
$X\overset d=Z_1+Z_2$ for iid bounded
random variables $Z_1,Z_2$.
Using independent copies $Z_{i,j}$,
we have $X^{\mathbf w}\overset d=
\sum_{i=1}^n w_iZ_{i,1}
+\sum_{i=1}^n w_iZ_{i,2}$.
The two sums on the right are iid.
Hence, $\mathcal L(X^{\mathbf w})\in\mathcal D_2$,
and $\rho(X^{\mathbf w})=\E X=\rho(X)$.
Thus, $\rho$ satisfies \IDC.
To show that \IPM\ fails, let
$X\sim\mathrm{Bernoulli}(1/2)$.
The distribution of $X^{[2]}$ belongs
to $\mathcal D_2$, so $\rho(X^{[2]})=1/2$.
On the other hand, $X^{[3]}$ has exactly
four support points: $\left\{0, 1/3, 2/3,1\right\}$.
A sum of two iid random variables cannot
have exactly four support points.
Suppose, for contradiction, that
$\mathcal L(X^{[3]})\in\mathcal D_2$.
Then $X^{[3]}\overset d=Z_1+Z_2$
for some iid random variables $Z_1,Z_2$.
Since $X^{[3]}$ has exactly four support
points, $Z_1$ and $Z_2$ must be discrete
with finite support, otherwise, their sum
would have infinitely many support points.
If $Z_1$ takes at least three distinct
values, then $Z_1+Z_2$ takes at least
five distinct values. On the other hand,
if $Z_1$ takes at most two distinct
values, $Z_1+Z_2$ takes at most three
distinct values. Both contradict the
fact that $X^{[3]}$ has exactly four
support points. Hence,
$\mathcal L(X^{[3]})\notin\mathcal D_2$
and $\rho(X^{[3]})=3/2
>1/2=\rho(X^{[2]})$.
Hence, \IPM\ fails, and therefore
\IDM\ also fails.
\end{example}

\begin{example}[$\IPM\nRightarrow\IDC$]
\label{ex:IPMnotIDC}
For any nonconstant $X\in L^\infty$, define
\[
\rho(X)=\E[X]+
\frac{\E[(X-\E[X])^3]}{\operatorname{Var}(X)^2}.
\]
For constants, set $\rho(c)=c$ for all $c\in\R$.
Then $\rho$ is normalized, law invariant and cash additive.
It satisfies \IPM\
(and hence \IPC), but fails \IDC\
and \IDM.
In fact, 
for iid copies $X_1,\ldots,X_n$,
$\Var(X^{[n]})={\Var(X)}/n$ and $\E[(X^{[n]}-\E X)^3]
={\E[(X-\E X)^3]}/{n^2}$.
Hence, $\rho(X^{[n]})=\rho(X)$,
which implies \IPM.
To show that \IDC\ fails, let
$X\sim\mathrm{Bernoulli}(1/3)$ and set
$Y=1/3X_1+2/3X_2$.
Since $\Var(X)=2/9$ and $\E[(X-\E X)^3]={2}/{27}$,
independence gives $\Var(Y)=5/9\Var(X)$ and $\E[(Y-\E Y)^3]
=1/3\E[(X-\E X)^3]$.
Therefore, $\rho(Y)-\rho(X)=3/{25}>0$.
Thus $\rho$ fails \IDC\ and hence \IDM.
\end{example}

Examples~\ref{ex:D2} and~\ref{ex:IPMnotIDC}
establish that \IDC\ and \IPM\ are incomparable
among general law-invariant functionals.
In particular, neither diversification relative
to a single exposure nor monotonicity in the
size of equally weighted pools is sufficient
to guarantee the other.

Together with the shortfall and OCE examples,
these results show that the weaker iid
diversification properties capture distinct
aspects of diversification preferences.
Even when \IDC\ and \IPM\ hold jointly,
they need not imply \IDM.
The equivalences between \IDM\ and functional
convexity established earlier therefore
rely on the stronger diversification requirement
and the specific structure of the risk functionals
under consideration.

\section{Conclusion} 
This paper studies the relationship between diversification preferences over independent and identically distributed losses and the convexity of risk functionals.
We introduce four iid different versions of diversification properties and
establish their general implication relationships with quasiconvexity and convex-order consistency.
Both quasiconvexity and convex-order consistency imply all four iid diversification properties.
Moreover, quasiconvexity implies convex-order consistency
under lower semicontinuity with respect to the $L^\infty$-norm.

Our main results show that iid diversification monotonicity
characterizes convexity for shortfall risk measures, optimized
certainty equivalents under the uniform gap condition, and
continuous distortion risk measures. For expected-loss functionals,
even the weakest requirement, iid pooling consistency, is enough
to characterize convexity. These results link preferences over
portfolios of iid losses to the shape of the generating loss or
distortion function.

The weaker diversification properties, however, do not
generally characterize convexity. Our counterexamples for shortfall risk measures and OCEs show that preferring diversified portfolios to a single exposure and preferring
larger equally weighted pools, even when both preferences hold, do not necessarily imply a preference for more balanced allocations. Moreover, we show that neither of
these two weaker properties implies the other in general.
Overall, our findings clarify the implications of different diversification preferences for risk functionals and identify settings in which a preference for more
balanced allocations among iid risks characterizes
convexity.

\appendix

\section{Proof of Lemma \ref{lem:localization}}
\label{app:localization}

\begin{proof}
For $\epsilon\in(0,1/2)$, write
$X_\epsilon^V=(1-2\epsilon)B+\epsilon V$ and $X_\epsilon^W=(1-2\epsilon)B+\epsilon W$.
By \eqref{eq:distortion},
\begin{align*}
\rho_h(X_\epsilon^V)-\rho_h(X_\epsilon^W)
=\int_\R
\left[
h(\p(X_\epsilon^V>t))
-h(\p(X_\epsilon^W>t))
\right]\d t.
\end{align*}

Set $a=\p(B<0)=1-q-r$.
Since $|B|\ge c$ on $\{B\ne0\}$ for some
$c>0$, and $V,W$ are bounded, there exists
$M>0$ such that $|V|,|W|\le M$.
Fix $C>M$ and take $0<\epsilon<{c}/{(2c+M+C)}<1/2$.
Then, for every $|z|\le C$, we have
\[
\begin{aligned}
X_\epsilon^V
&\ge(1-2\epsilon)c-\epsilon M
>\epsilon C\ge\epsilon z,
&&\text{on }\{B>0\},\\
X_\epsilon^V
&\le-(1-2\epsilon)c+\epsilon M
<-\epsilon C\le\epsilon z,
&&\text{on }\{B<0\},\\
X_\epsilon^V
&=\epsilon V,
&&\text{on }\{B=0\}.
\end{aligned}
\]
Consequently, $\p(X_\epsilon^V>\epsilon z)
=\p(B>0)+\p(B=0,V>z)
=q+r\p(V>z)$,
where the last equality follows from
independence of $B$ and $V$.
Similarly, $\p(X_\epsilon^W>\epsilon z)=q+r\p(W>z)$.

Consequently, by the change of variable
$t=\epsilon z$,
\begin{align*}
\frac{1}{\epsilon}
\int_{-C\epsilon}^{C\epsilon}
\left[
h(\p(X_\epsilon^V>t))
-h(\p(X_\epsilon^W>t))
\right]\d t
=
\int_\R
\left[
h\bigl(q+r\p(V>z)\bigr)
-h\bigl(q+r\p(W>z)\bigr)
\right]\d z,
\end{align*}
where the equlaity holds 
since $|V|,|W|\le M<C$,
\[
\p(V>z)=\p(W>z)
=\begin{cases}
1,&z<-C,\\
0,&z>C.
\end{cases}
\]

It remains to show that the contribution
outside $[-C\epsilon,C\epsilon]$ is $o(\epsilon)$.
By independence of $B$ and $V$,
\[
\begin{aligned}
\p(X_\epsilon^V>t)
=\E\left[
\p\left(
B>\frac{t-\epsilon V}{1-2\epsilon}
\,\middle|\,V
\right)\right]
=\E\left[
1-F_B\left(
\frac{t-\epsilon V}{1-2\epsilon}
\right)\right],
\end{aligned}
\]
and similarly for $W$.
Let $s_1,\ldots,s_{2k}$ denote the distinct
nonzero breakpoints of $F_B$, and define
\[
E_\varepsilon
=\bigcup_{j=1}^{2k}
\left[
(1-2\varepsilon)s_j-\varepsilon M,\,
(1-2\varepsilon)s_j+\varepsilon M
\right].
\]
Since there are finitely many breakpoints,
$|E_\epsilon|=O(\epsilon)$.

For $t\notin[-C\epsilon,C\epsilon]\cup E_\epsilon$,
the interval
\[
I_\epsilon(t)=
\left[
\frac{t-\epsilon M}{1-2\epsilon},
\frac{t+\epsilon M}{1-2\epsilon}
\right]
\]
contains no breakpoint of $F_B$.
As $|V|,|W|\le M$, both
$(t-\epsilon V)/(1-2\epsilon)$ and
$(t-\epsilon W)/(1-2\epsilon)$ belong to
$I_\epsilon(t)$.
Since $F_B$ is affine on this interval,
independence and $\E V=\E W$ imply
$\p(X_\epsilon^V>t)
=\p(X_\epsilon^W>t)$.
Thus, the integrand vanishes outside
$[-C\epsilon,C\epsilon]\cup E_\epsilon$.

It remains to consider $t\in E_\epsilon$.
Since the nonzero breakpoints are bounded
away from zero, $E_\epsilon$ is disjoint from
$[-C\epsilon,C\epsilon]$ for all sufficiently
small $\epsilon>0$.
Moreover, $F_B$ is Lipschitz continuous
in a neighborhood of each nonzero breakpoint,
with a common constant $L>0$. Thus,
\[
\begin{aligned}
\left|\p(X_\epsilon^V>t)
-\p(X_\epsilon^W>t)\right|
\le
\frac{L\epsilon}{1-2\epsilon}\E|V-W|
=O(\epsilon),
\qquad t\in E_\epsilon.
\end{aligned}
\]
Since $h$ is uniformly continuous on $[0,1]$, $\sup_{t\in E_\epsilon}
\left|
h(\p(X_\epsilon^V>t))
-h(\p(X_\epsilon^W>t))
\right|=o(1)$.
Together with $|E_\epsilon|=O(\epsilon)$,
this yields
\[
\begin{aligned}
\left|
\int_{E_\epsilon}
\left[
h(\p(X_\epsilon^V>t))
-h(\p(X_\epsilon^W>t))
\right]\d t
\right|
\le |E_\epsilon|
\sup_{t\in E_\epsilon}
\left|
h(\p(X_\epsilon^V>t))
-h(\p(X_\epsilon^W>t))
\right|
=o(\epsilon).
\end{aligned}
\]
Hence, the contribution outside
$[-C\epsilon,C\epsilon]$ is $o(\epsilon)$.
Combining this with the contribution from
$[-C\epsilon,C\epsilon]$, we obtain
\begin{align*}
\lim_{\epsilon\downarrow0}\frac{1}{\epsilon}
\left[
\rho_h(X_\epsilon^V)
-\rho_h(X_\epsilon^W)
\right]
=
\int_\R
\left[
h\bigl(q+r\p(V>z)\bigr)
-h\bigl(q+r\p(W>z)\bigr)
\right]\d z,
\end{align*}
which proves \eqref{eq:localizationlimit}.
\end{proof}

\bibliographystyle{apalike}
\bibliography{ref}

@article{HWWX26,
  author  = {Han, Xia and Wang, Qiuqi and Wang, Ruodu and Xia, Jianming},
  title   = {Cash-subadditive risk measures without quasi-convexity},
  journal = {Mathematics of Operations Research},
  year    = {2026},
  volume  = {51},
  number  = {2},
  pages   = {1205--1226},
  doi     = {10.1287/moor.2022.0312}
}

@book{D12,
  title={Monetary utility functions},
  author={Delbaen, Freddy},
  publisher={Osaka Univesity Press},
  year={2012}
}

@article{samuelson1967diversification,
  author  = {Samuelson, Paul A.},
  title   = {General proof that diversification pays},
  journal = {Journal of Financial and Quantitative Analysis},
  volume  = {2},
  number  = {1},
  pages   = {1--13},
  year    = {1967},
  doi     = {10.2307/2329779}
}

@article{CEW25b,
  author  = {Chen, Y. and Embrechts, P. and Wang, R.},
  title   = {Technical Note---An unexpected stochastic dominance:
             {Pareto} distributions, dependence, and diversification},
  journal = {Operations Research},
  volume  = {73},
  number  = {3},
  pages   = {1336--1344},
  year    = {2025}
}

@article{benartzi2001naive,
  author  = {Benartzi, Shlomo and Thaler, Richard H.},
  title   = {Naive diversification strategies in defined contribution
             saving plans},
  journal = {American Economic Review},
  volume  = {91},
  number  = {1},
  pages   = {79--98},
  year    = {2001},
  doi     = {10.1257/aer.91.1.79}
}

@article{chateauneuf2002diversification,
  author  = {Chateauneuf, Alain and Tallon, Jean-Marc},
  title   = {Diversification, convex preferences and non-empty core
             in the {Choquet} expected utility model},
  journal = {Economic Theory},
  volume  = {19},
  number  = {3},
  pages   = {509--523},
  year    = {2002},
  doi     = {10.1007/s001990000152}
}

@article{dekel1989asset,
  author  = {Dekel, E.},
  title   = {Asset demand without the independence axiom},
  journal = {Econometrica},
  volume  = {57},
  pages   = {163--169},
  year    = {1989}
}

@article{ArtznerEtAl,
  author  = {Artzner, Philippe and Delbaen, Freddy and Eber, Jean-Marc and Heath, David},
  title   = {Coherent Measures of Risk},
  journal = {Mathematical Finance},
  year    = {1999},
  volume  = {9},
  number  = {3},
  pages   = {203--228},
  doi     = {10.1111/1467-9965.00068}
}

@article{BenTalTeboulle,
  author  = {Ben-Tal, Aharon and Teboulle, Marc},
  title   = {An Old-New Concept of Convex Risk Measures: The Optimized Certainty Equivalent},
  journal = {Mathematical Finance},
  year    = {2007},
  volume  = {17},
  number  = {3},
  pages   = {449--476},
  doi     = {10.1111/j.1467-9965.2007.00311.x}
}

@article{CVMM,
  author  = {Cerreia-Vioglio, Simone and Maccheroni, Fabio and Marinacci, Massimo and Montrucchio, Luigi},
  title   = {Risk Measures: Rationality and Diversification},
  journal = {Mathematical Finance},
  year    = {2011},
  volume  = {21},
  number  = {4},
  pages   = {743--774},
  doi     = {10.1111/j.1467-9965.2010.00450.x}
}

@book{DenuitEtAl,
  author    = {Denuit, Michel and Dhaene, Jan and Goovaerts, Marc and Kaas, Rob},
  title     = {Actuarial Theory for Dependent Risks: Measures, Orders and Models},
  publisher = {John Wiley \& Sons},
  address   = {Chichester},
  year      = {2005},
  doi       = {10.1002/0470016450}
}

@article{FollmerSchied,
  author  = {F{\"o}llmer, Hans and Schied, Alexander},
  title   = {Convex Measures of Risk and Trading Constraints},
  journal = {Finance and Stochastics},
  year    = {2002},
  volume  = {6},
  number  = {4},
  pages   = {429--447},
  doi     = {10.1007/s007800200072}
}

@book{follmer2016stochastic,
  author    = {F{\"o}llmer, Hans and Schied, Alexander},
  title     = {Stochastic Finance: An Introduction in Discrete Time},
  edition   = {4},
  publisher = {De Gruyter},
  address   = {Berlin, Boston},
  year      = {2016},
  doi       = {10.1515/9783110463453}
}

@article{FrittelliGianin,
  author  = {Frittelli, Marco and Rosazza Gianin, Emanuela},
  title   = {Putting Order in Risk Measures},
  journal = {Journal of Banking \& Finance},
  year    = {2002},
  volume  = {26},
  number  = {7},
  pages   = {1473--1486},
  doi     = {10.1016/S0378-4266(02)00270-4}
}

@misc{HLW,
  author        = {He, Xiangxin and Liu, Fangda and Wang, Ruodu},
  title         = {Diversification Preferences and Risk Attitudes},
  year          = {2026},
  eprint        = {2601.04067},
  archivePrefix = {arXiv},
  note          = {Preprint, arXiv:2601.04067v2},
  url           = {https://arxiv.org/abs/2601.04067v2}
}

@book{MOA,
  author    = {Marshall, Albert W. and Olkin, Ingram and Arnold, Barry C.},
  title     = {Inequalities: Theory of Majorization and Its Applications},
  edition   = {2},
  publisher = {Springer},
  address   = {New York},
  year      = {2011},
  doi       = {10.1007/978-0-387-68276-1}
}

@article{RothschildStiglitz,
  author  = {Rothschild, Michael and Stiglitz, Joseph E.},
  title   = {Increasing Risk: {I}. A Definition},
  journal = {Journal of Economic Theory},
  year    = {1970},
  volume  = {2},
  number  = {3},
  pages   = {225--243},
  doi     = {10.1016/0022-0531(70)90038-4}
}

@article{Strassen,
  author  = {Strassen, Volker},
  title   = {The Existence of Probability Measures with Given Marginals},
  journal = {Annals of Mathematical Statistics},
  year    = {1965},
  volume  = {36},
  number  = {2},
  pages   = {423--439},
  doi     = {10.1214/aoms/1177700153}
}

@article{WWW,
  author  = {Wang, Qiuqi and Wang, Ruodu and Wei, Yunran},
  title   = {Distortion Riskmetrics on General Spaces},
  journal = {ASTIN Bulletin},
  year    = {2020},
  volume  = {50},
  number  = {3},
  pages   = {827--851},
  doi     = {10.1017/asb.2020.14}
}

@article{WWWm,
  author  = {Wang, Ruodu and Wei, Yunran and Willmot, Gordon E.},
  title   = {Characterization, Robustness, and Aggregation of Signed {Choquet} Integrals},
  journal = {Mathematics of Operations Research},
  year    = {2020},
  volume  = {45},
  number  = {3},
  pages   = {993--1015},
  doi     = {10.1287/moor.2019.1020}
}

@article{WangYoungPanjer,
  author  = {Wang, Shaun S. and Young, Virginia R. and Panjer, Harry H.},
  title   = {Axiomatic Characterization of Insurance Prices},
  journal = {Insurance: Mathematics and Economics},
  year    = {1997},
  volume  = {21},
  number  = {2},
  pages   = {173--183},
  doi     = {10.1016/S0167-6687(97)00031-0}
}

@article{Yaari,
  author  = {Yaari, Menahem E.},
  title   = {The Dual Theory of Choice under Risk},
  journal = {Econometrica},
  year    = {1987},
  volume  = {55},
  number  = {1},
  pages   = {95--115},
  doi     = {10.2307/1911158}
}

@article{MaoWang2020,
  author  = {Mao, Tiantian and Wang, Ruodu},
  title   = {Risk Aversion in Regulatory Capital Principles},
  journal = {SIAM Journal on Financial Mathematics},
  year    = {2020},
  volume  = {11},
  number  = {1},
  pages   = {169--200},
  doi     = {10.1137/18M121842X}
}

@book{Papadopoulos2005,
  author    = {Papadopoulos, Athanase},
  title     = {Metric Spaces, Convexity and Nonpositive Curvature},
  series    = {IRMA Lectures in Mathematics and Theoretical Physics},
  volume    = {6},
  publisher = {European Mathematical Society},
  address   = {Z{\"u}rich},
  year      = {2005},
  doi       = {10.4171/010},
  isbn      = {978-3-03719-010-4}
}

@article{MarshallProschan1965,
  author  = {Marshall, Albert W. and Proschan, Frank},
  title   = {An Inequality for Convex Functions Involving Majorization},
  journal = {Journal of Mathematical Analysis and Applications},
  year    = {1965},
  volume  = {12},
  number  = {1},
  pages   = {87--90}
}

@article{Ma2000,
  author  = {Ma, Chunsheng},
  title   = {Convex Orders for Linear Combinations
             of Random Variables},
  journal = {Journal of Statistical Planning and Inference},
  year    = {2000},
  volume  = {84},
  number  = {1--2},
  pages   = {11--25},
  doi     = {10.1016/S0378-3758(99)00143-3}
}

@incollection{Kochar2022,
  author    = {Kochar, Subhash C.},
  title     = {Stochastic Comparisons of Weighted
               Sums of Random Variables},
  booktitle = {Stochastic Comparisons with Applications:
               In Order Statistics and Spacings},
  publisher = {Springer},
  year      = {2022},
  pages     = {233--255},
  doi       = {10.1007/978-3-031-12104-3_9}
}

@article{BKMS2021,
  author  = {Bellini, Fabio and Koch-Medina, Pablo and Munari, Cosimo and Svindland, Gregor},
  title   = {Law-Invariant Functionals on General Spaces of Random Variables},
  journal = {SIAM Journal on Financial Mathematics},
  year    = {2021},
  volume  = {12},
  number  = {1},
  pages   = {318--341}
}

\end{document}